\documentclass[final,3p,twocolumn,times]{elsarticle}
\usepackage{amsmath,amssymb,graphicx}
\usepackage{xcolor}

\colorlet{redtext}{black}
\usepackage[hidelinks]{hyperref}

\journal{Physics Letters B}
\begin{document}
\begin{frontmatter}

\title{Minimum assimilation energy of extremal quantum Oppenheimer-Snyder black holes}
\author{S. Habib Mazharimousavi}
\ead{habib.mazhari@emu.edu.tr}
\address{Department of Physics, Faculty of Arts and Sciences, Eastern Mediterranean
University, Famagusta, North Cyprus via Mersin 10, T\"{u}rkiye}
\begin{abstract}
In this Letter, we investigate the minimum energy required
to excite an extremal black hole in the quantum
Oppenheimer-Snyder model by extending Hod's semiclassical
thought experiment. Unlike the Reissner-Nordstr\"om black
hole, the existence of an extremal configuration in this
model is itself a consequence of a quantum-gravitational
correction to the Schwarzschild geometry. We consider a
neutral massive spherical shell surrounding the extremal
black hole and determine the minimum energy delivered to
the black hole when a new outer horizon engulfs the shell,
subject to a quantum localization constraint. To examine
the role of the effective gravitational dynamics, we perform
the analysis using the ordinary Israel junction conditions
and two effective Hamiltonian formulations. Although all
three prescriptions recover the classical junction
conditions, they predict substantially different
assimilation energies  and, in one case, a different asymptotic power law in
the formal large-quantum-parameter regime. Our results reveal that the quantum
correction plays a dual role: it gives rise to the extremal
 configuration and modifies the relation between the local
gravitational mass and the ADM mass. The minimum assimilation energy
is therefore not determined by the quantum-corrected
geometry alone but also depends on the effective dynamics
governing the absorption process.  The minima refer to
admissible limiting horizon configurations, not to a proven
dynamically attainable threshold or a spectral gap.
\end{abstract}
\end{frontmatter}

\section{Introduction}

For a near-extremal Reissner-Nordstr\"om (RN) black hole of mass $M$, the statistical description breaks down when the excitation energy becomes comparable to the Hawking temperature, at a scale of order $\hbar^2/M^3$ \cite{Preskill}. D-brane models show a gap in near-supersymmetric black holes \cite{Maldacena}. For supersymmetric charged black holes, it is $1/(8Q^3)$ in Planck units \cite{MaldacenaStrominger,Heydeman}, whereas the nonsupersymmetric RN spectrum is continuous at that scale \cite{Iliesiu}. Hod in \cite{Hod} recovered the same characteristic scale semiclassically by slowly lowering a neutral massive spherical shell towards an extremal RN black hole. In \cite{Hod}, gravitational backreaction prevents the complete redshift of the shell energy, while quantum localization limits its proper mass. This yields $E_{\rm gap}^{\rm RN}\simeq\hbar^2/(8M^3)$ for macroscopic black holes \cite{Hod}. We interpret this quantity as an absorption threshold, rather than a spectral gap.

In the quantum Oppenheimer-Snyder (qOS) model of Lewandowski \emph{et al.} \cite{qOS}, a quantum correction to the Schwarzschild geometry produces a minimum mass for horizon formation, at which the two horizons coincide. Unlike the RN case, extremality itself is quantum-induced. We extend Hod's thought experiment to this geometry, distinguishing the mass threshold for horizon formation from the energy required to excite an existing extremal configuration. Since effective shell dynamics need not be unique \cite{FazziniShock,Giesel}, we compare the ordinary Israel conditions with two Hamiltonian prescriptions \cite{FazziniShell,Bobula,Sahlmann}. 

\section{Description of the physical system}
The static exterior metric of the original qOS model \cite{qOS} is 
\begin{equation}
 ds^2=-f(r;M)dt^2+\frac{dr^2}{f(r;M)}+r^2d\Omega^2,
\end{equation}
where
\begin{equation}
 f(r;M)=1-\frac{2M}{r}+\frac{\alpha M^2}{r^4}.
 \label{metric}
\end{equation}
Here $\alpha=16\sqrt{3}\pi\gamma^3\hbar$ and $\gamma$ is the Barbero-Immirzi parameter.  Throughout this Letter $G=c=1$, with $\hbar$ retained explicitly. Furthermore, both $\alpha$ and $\hbar$ have dimensions of length squared. Numerical Planck units additionally set $\hbar=1$. The extremality conditions i.e., $f(r_e;M_e)=\partial_r f(r_e;M_e)=0$, yield
\begin{equation}
 M_e=\frac{4\sqrt{\alpha}}{3\sqrt{3}},
 \label{extreme}
\end{equation}
and 
\begin{equation}
r_e=\frac{2\sqrt{\alpha}}{\sqrt{3}},
\end{equation}
so that $r_e=3M_e/2$. Accordingly, the static metric has two positive horizons for $M>M_e$, a degenerate horizon for $M=M_e$, and no positive horizon for $M<M_e$. Finally, the extremal metric function admits the factorization given by
\begin{equation}
 f(r;M_e)=\frac{(r-r_e)^2(3r^2+2r_er+r_e^2)}{3r^4}.
 \label{factor}
\end{equation}

We consider an extremal qOS black hole surrounded by a concentric neutral thin shell of areal radius $R$ and proper mass $m=4\pi R^2\sigma$, where $\sigma$ is its surface energy density. We model the two sides of the shell by members of the same qOS family, with a common $\alpha$ and mass parameters $M_e$ and $M_e+E$, respectively. Here $E$ denotes the difference in ADM masses. This is an effective matching ansatz, not a consequence of a Birkhoff theorem for the underlying quantum theory. We adopt the ordinary Israel junction conditions \cite{Israel} as an effective Einstein-gravity prescription, denoted (I) in the sequel.  On the ordinary orientation branch, where the normal directed from the interior to the exterior points toward increasing areal radius on both sides, they yield
\begin{equation}
 \sqrt{f_-+\dot R^2}-\sqrt{f_++\dot R^2}=\frac{m}{R},
 \label{junction}
\end{equation}
where $f_\pm=f(R;M_\pm)$, $M_-=M_e$, $M_+=M_e+E$, and the dot denotes differentiation with respect to shell proper time. Squaring Eq. \eqref{junction} yields
\begin{align}
 \left(1-\frac{\alpha M_e}{R^3}\right)E-\frac{\alpha E^2}{2R^3}
 =m\sqrt{f_-+\dot R^2}-\frac{m^2}{2R}.
 \label{energy}
\end{align}
Unlike the RN spacetime at fixed electric charge, the
quantum correction in the qOS metric depends explicitly
on the mass parameter and therefore differs on the two
sides of the shell. To clarify its contribution, we
introduce the Misner-Sharp mass $\mathcal{M}(r)$ through
$f(r;M)=1-2\mathcal{M}(r)/r$. For the qOS geometry,
this gives
\begin{equation}
 \mathcal{M}(r)=M-\frac{\alpha M^2}{2r^3}.
\end{equation}
While $M$ denotes the ADM mass measured at spatial
infinity, $\mathcal{M}(r)$ represents the gravitational
energy contained within a sphere of areal radius $r$.
Consequently, the left-hand side of Eq. \eqref{energy}
represents the jump in the Misner-Sharp mass across
the shell, namely
\begin{equation}
 [\mathcal{M}(R)]
 =E-\frac{\alpha(2M_eE+E^2)}{2R^3}.
\end{equation}
The difference between $E$ and $[\mathcal{M}(R)]$
is associated with the change in the effective
gravitational energy distributed outside the shell.
This contribution is absent in the RN case when the
electric charge is kept fixed.

For a small excitation above extremality, i.e.,
$E\ll M_e$ and $R\simeq r_e$, we obtain
\begin{equation}
 [\mathcal{M}(R)]\simeq
 \left(1-\frac{\alpha M_e}{r_e^3}\right)E
 =\frac{E}{2},
\end{equation}
where we have used the extremality condition
$r_e^3=2\alpha M_e$. Hence, to leading order, the
ADM mass increase is twice the corresponding jump
in the Misner-Sharp mass at the shell. As we shall
see below, this distinction has a direct consequence
for the minimum assimilation energy.

The effective vacuum geometry is not uniquely fixed by spherical symmetry. The time-independent solutions of Ref. \cite{Cafaro} contain an additional parameter $B$ related to the energy of the collapsing dust. We restrict both regions to the marginally bound member $B=0$, namely the original qOS metric.  This choice is made to isolate the original qOS geometry rather than to infer the vacuum member selected by a general shell. Since Birkhoff's theorem does not hold at the effective level, this is a restriction on the matching ansatz, not a prediction for arbitrary shells \cite{FazziniShell}.

\section{Assimilation energies}
 Throughout, the minimum assimilation energy means the minimum ADM mass difference among outer-horizon endpoints satisfying the selected shell prescription, branch, and localization bound. It is not necessarily the infimum over dynamically realizable lowering trajectories.
\subsection{(I) Ordinary Israel junction conditions}
\begin{figure*}[t]
 \centering
 \includegraphics[width=\textwidth]{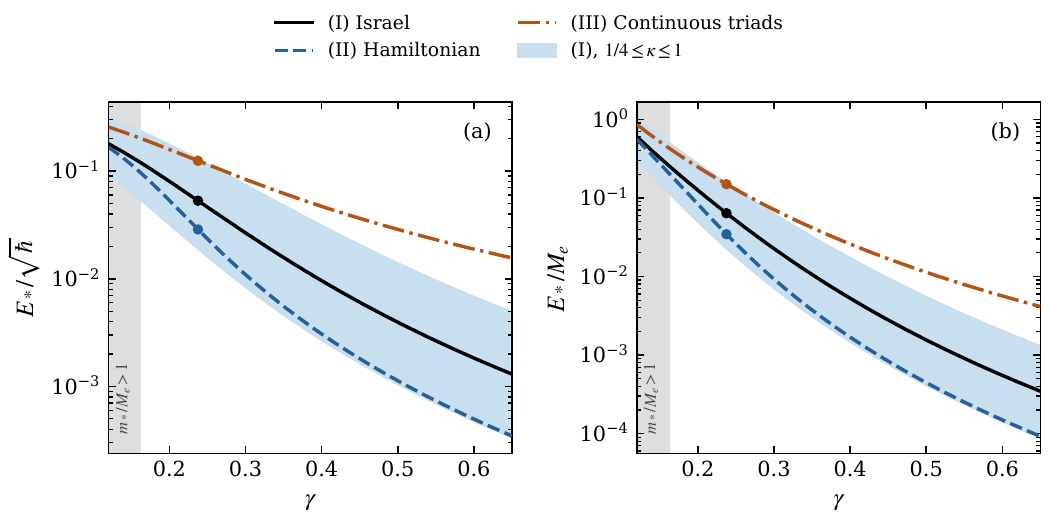}
 \caption{The limiting assimilation energy $E_*$ in Planck units (a) and relative to the extremal mass (b), for the localization bound $mR\ge\kappa\hbar$ with $\kappa=1/2$. Black solid line: prescription (I), calculated from Eqs. \eqref{root} and \eqref{gap}. Blue dashed line: (II), Eq. \eqref{rootII}. Orange dash-dotted line: (III), Eqs. \eqref{SZjunction} and \eqref{SZrest}. Light-blue band: (I) with $1/4\le\kappa\le1$. Grey region: $m_*/M_e>1$ in (I), indicating the absence of a light-shell hierarchy.  The dots mark the reference values in Table \ref{tab:rules} at $\gamma=0.2375$. The curves represent effective shell models, and (III) is minimized on the selected canonical branch.}
 \label{fig:gap}
\end{figure*}
Following Ref. \cite{Hod}, we consider an idealized quasistatic lowering sequence, with $\dot R\to0$, in which the ADM energy remaining in the system is reduced by external work. The limiting configuration is reached when the outer horizon of the exterior geometry coincides with the shell, $f_+=0$. Equation \eqref{junction} then reduces to
\begin{equation}
 m=R\sqrt{f(R;M_e)},
 \label{critical}
\end{equation}
which upon using Eq. \eqref{factor}, we find
\begin{equation}
 m=\frac{R-r_e}{\sqrt{3}R}\sqrt{3R^2+2r_eR+r_e^2},\quad R>r_e.
 \label{massradius}
\end{equation}
The right-hand side is strictly increasing for $R>r_e$, since both $R$ and $f(R;M_e)$ increase there. Hence a unique limiting radius exists for every $m>0$.

 The final ADM mass $M_f(R)=M_+$ at an outer-horizon endpoint is obtained by solving $f(R;M_f)=0$ for $M_f$. The branch connected to the Schwarzschild limit gives
\begin{equation}
 M_f(R)=\frac{R^2}{R+\sqrt{R^2-\alpha}},\qquad R\ge r_e.
 \label{finalmass}
\end{equation}
The other algebraic branch lies on an inner horizon and is excluded here. The function $M_f(R)$ increases strictly for $R>r_e$. Indeed, implicit differentiation gives $dM_f/dR=-f_r/f_M>0$ on this branch. The limiting energy is therefore obtained to be
\begin{equation}
 E_{\min}(m)=\frac{R^2}{R+\sqrt{R^2-\alpha}}-M_e,
 \label{emin}
\end{equation}
with $R$ fixed by Eq. \eqref{massradius}. A shell reaching the outer horizon with a nonzero radial velocity satisfies $m/R=\sqrt{f_-+\dot R^2}-|\dot R|\le\sqrt{f_-}$. Its engulfing radius and corresponding ADM energy cannot be smaller than the quasistatic limiting values at fixed $m$. The limiting energy nevertheless tends to zero as $m\to0$, and the effective geometry by itself does not establish a nonzero excitation energy.

We now adopt the quantum localization prescription of Ref. \cite{Hod,Garay}, $mR\ge\hbar/2$, interpreting the shell radius as the characteristic localization scale. At assimilation, Eq. \eqref{junction} implies $R^2\sqrt{f_-}\ge mR\ge\hbar/2$. The smallest admissible radius, denoted by $R_*$, is consequently attained in the quasistatic limit at saturation of the localization bound. We obtain
\begin{equation}
 R_*^4-2M_eR_*^3+\alpha M_e^2=\frac{\hbar^2}{4},
 \label{quartic}
\end{equation}
or equivalently,
\begin{equation}
 (R_*-r_e)^2(3R_*^2+2r_eR_*+r_e^2)=\frac{3\hbar^2}{4}.
 \label{root}
\end{equation}
The left-hand side vanishes at $r_e$ and increases strictly for $R_*>r_e$. Hence Eq. \eqref{root} has precisely one root in this interval. The associated shell mass is $m_*=\hbar/(2R_*)$. The minimum assimilation energy is
\begin{equation}
 E_*=\frac{R_*^2}{R_*+\sqrt{R_*^2-\alpha}}-M_e.
 \label{gap}
\end{equation}
Equations \eqref{root} and \eqref{gap} are the results of prescription (I). No expansion in the shell mass has been made.

To exhibit the role of the quantum correction, let $x=R_*/r_e$ and $\lambda=\alpha/\hbar=16\sqrt{3}\pi\gamma^3$. Equation \eqref{root} reduces to
\begin{equation}
 (x-1)^2(3x^2+2x+1)=\frac{27}{64\lambda^2},\quad x>1.
 \label{dimensionless}
\end{equation}
It follows that
\begin{equation}
  E_*=\sqrt{\hbar}\,\mathcal G(\gamma),\label{scaling}
 \end{equation}
where
\begin{equation}
     \mathcal G(\gamma)=\frac{2\sqrt{\lambda}}{\sqrt{3}}
 \left(\frac{x^2}{x+\sqrt{x^2-3/4}}-\frac23\right).
\end{equation}
Restoring $G$ and $c$, the prefactor in Eq. \eqref{scaling} is the Planck energy $\sqrt{\hbar c^5/G}$. The scaling follows from the absence of an independent classical extremal mass scale in the qOS model. It is fixed by dimensional analysis, and the dynamical information is contained in $\mathcal G(\gamma)$. For comparison, in the formal regime $\alpha\gg\hbar$, Eqs. \eqref{massradius} and \eqref{emin} give
\begin{equation}
 R-r_e\simeq\frac{m}{\sqrt{2}},
\end{equation}
and 
\begin{equation}
  E_{\min}\simeq\frac{m^2}{r_e}.
\end{equation}
Furthermore, considering $m_*\simeq\hbar/(2r_e)$, one obtains
\begin{equation}
 E_*\simeq\frac{\hbar^2}{4r_e^3}
 =\frac{3\sqrt{3}\hbar^2}{32\alpha^{3/2}}.
 \label{approx}
\end{equation}
This expression recovers the inverse-cubic dependence on the extremal length scale familiar from the RN calculation, with a different coefficient.  At equal extremal radii, this coefficient is twice the RN value. Indeed, the double-root expansion of the horizon condition gives $f_M E+f_{rr}(R-r_e)^2/2\simeq0$, while Eq. \eqref{critical} gives $m^2\simeq r_e^2 f_{rr}(R-r_e)^2/2$, with the derivatives evaluated at extremality. Hence one gets $E\simeq-m^2/(r_e^2 f_M)$. At fixed charge $f_M=-2/r_e$ for RN, whereas $f_M=-1/r_e$ for qOS. With the same localization bound and engulfing-horizon condition as in Ref. \cite{Hod}, this accounts for the factor of two. In the original qOS model, however, $\alpha$ is proportional to $\hbar$. The formal regime of Eq. \eqref{approx} is not parametrically controlled for conventional values of $\gamma$, and Eq. \eqref{approx} agrees with the exact result to within $10\%$ only for $\gamma\gtrsim0.57$. In the opposite limit, $\gamma\to0$ at fixed $\hbar$, the correction to the metric disappears, but $E_*$ does not. It tends to $\sqrt{2\hbar}/4$, the value that the same conditions give for a shell around a vanishing seed mass in flat space. This is a formal vanishing-seed-mass limit, not a classical limit at fixed black-hole mass. In prescription (I), the quantum correction reduces the assimilation energy relative to this reference value rather than generating the nonzero threshold by itself.

 For illustration, we choose $\gamma=0.2375$, motivated by LQG black-hole entropy calculations \cite{Domagala,Meissner}. In Planck units ($G=c=\hbar=1$), this gives $\alpha\simeq1.17$, $M_e\simeq0.83$ and $r_e\simeq1.25$. Solving Eq. \eqref{root} yields $R_*\simeq1.50$ and $m_*\simeq0.33$. The final mass is $M_f\simeq0.88$, and hence
\begin{equation}
 E_*\simeq0.053\sqrt{\hbar},
\end{equation}
and
\begin{equation}
 \frac{E_*}{M_e}\simeq0.064.
\end{equation}
In contrast, Eq. \eqref{approx} yields
\begin{equation}
 E_*\simeq0.13\sqrt{\hbar}.
\end{equation}
The discrepancy is substantial, consistent with $m_*/M_e\simeq0.40$.  Figure \ref{fig:gap}(a) illustrates the dependence of $\mathcal G(\gamma)=E_*/\sqrt{\hbar}$ in terms of $\gamma$.

\medskip\noindent\textit{Alternative effective shell prescriptions.}
The effective theory does not come with a unique rule for a thin shell. Weak solutions of the effective dust equations beyond shell crossing are not unique \cite{FazziniShock}, and polymerized junction conditions that differ from the classical ones in the presence of surface stress have been proposed \cite{Giesel} (the latter are not considered here). We repeat Hod's thought experiment using two published
Hamiltonian formulations for a dust shell, adopting the
qOS metric \eqref{metric} on both sides of the shell.
We retain the interior mass parameter $M_-=M_e$,
the exterior ADM mass parameter $M_+=M_e+E$,
and the quantum localization condition $mR\geq\hbar/2$.
The limiting assimilation configuration is reached
when the outer horizon of the exterior geometry
coincides with the shell, i.e., $f(R;M_+)=0$.

\subsection{(II) Hamiltonian junction condition}
Integrating the effective Hamiltonian constraint across the shell, in Painlev\'e-Gullstrand slices on each side, with the radial diffeomorphism constraint solved and the distributional terms shared equally between the two sides, motivates the following extension to two qOS vacuum regions \cite{FazziniShell,Bobula},
\begin{equation}
 M_+-M_-=\frac{m}{2}\left(\sqrt{f_-+\dot R^2}+\sqrt{f_++\dot R^2}\right).
 \label{ham}
\end{equation}
It was obtained for a Minkowski interior in Ref. \cite{FazziniShell} and for a homogeneous dust interior in Ref. \cite{Bobula}. Here we take the interior to be the static qOS geometry of mass $M_e$. By comparison, Eq. \eqref{junction} is equivalent to the same right-hand side equated to the jump of the Misner-Sharp mass, $M_\pm-\alpha M_\pm^2/(2R^3)$. At an outer-horizon endpoint, Eq. \eqref{ham} implies
\begin{equation}
 mR=\frac{2RE}{\sqrt{f_-+\dot R^2}+|\dot R|}
 \leq\frac{2RE}{\sqrt{f_-}}.
\end{equation}
 The right-hand side represents the largest admissible
value of $mR$ at a given radius $R$. To establish its
monotonicity with respect to $R$, we introduce
\begin{equation}
 \chi(R)=\sqrt{1-\frac{\alpha}{R^2}},
\end{equation}
where $1/2<\chi<1$ for $R>r_e$. Here and henceforth,
a prime denotes differentiation with respect to $R$.
Differentiating Eq. \eqref{finalmass} with respect
to $R$, one obtains
\begin{equation}
 M_f'=\frac{2\chi-1}{\chi(1+\chi)}.
\end{equation}
Regarding $M_f'$ as a function of $\chi$, we find
\begin{equation}
 \frac{dM_f'}{d\chi}
 =\frac{1+2\chi(1-\chi)}
 {\chi^2(1+\chi)^2}>0,
\end{equation}
and upon applying $\chi'=\alpha/(R^3\chi)>0$, the chain rule gives
\begin{equation}
 M_f''=\frac{dM_f'}{d\chi}\chi'>0.
\end{equation}
Thus, $M_f(R)$ is a strictly convex function of $R$.
Recalling that $M_f(r_e)=M_e$, we define its secant
slope between $r_e$ and $R$ as
\begin{equation}
 A(R)=\frac{M_f(R)-M_e}{R-r_e}.
\end{equation}
The strict convexity of $M_f(R)$ implies that $A(R)$
is positive and strictly increasing for $R>r_e$.

Using Eq. \eqref{factor}, the upper bound can be
expressed as the product $A(R)B_1(R)$, where
\begin{equation}
 B_1(R)=\frac{2\sqrt{3}R^3}
 {\sqrt{3R^2+2r_eR+r_e^2}}.
\end{equation}
The logarithmic derivative of $B_1(R)$ is given by
\begin{equation}
 \frac{B_1'}{B_1}
 =\frac{6R^2+5r_eR+3r_e^2}
 {R(3R^2+2r_eR+r_e^2)}>0.
\end{equation}
Consequently, the positivity and strict monotonicity of
$A(R)$ and $B_1(R)$ ensure that their product increases
monotonically from zero to infinity as $R$ varies
from $r_e$ to infinity. Since $M_f(R)$ increases, the first admissible endpoint is the quasistatic one at saturation of the localization bound, i.e.,
\begin{align}
 4R_*\left[M_f(R_*)-M_e\right]&=\hbar\sqrt{f(R_*;M_e)},
 \label{rootII}
\end{align}
and
\begin{align}
 E_*&=M_f(R_*)-M_e .
\end{align}
For $\alpha\gg\hbar$ one finds $E_*\simeq\hbar^2/(16r_e^3)$, that is one quarter of Eq. \eqref{approx}.

\subsection{(III) Canonical junction conditions with continuous triads}
Sahlmann and Zhang in \cite{Sahlmann} impose both the Hamiltonian and the diffeomorphism constraints at the shell, keeping the densitized triads continuous. With $\zeta=\sqrt{\alpha}/2$, $\omega=\sqrt{m^2+p^2}$, and $p$ the momentum conjugate to the shell radius $R$, $\{R,p\}=1$, their junction condition reads
\begin{align}
 \Theta&=\arcsin\left[\frac{\zeta}{R^2}\sqrt{\omega^2+2R\omega+2M_-R}\right],\nonumber\\
 \Theta&=\theta_++\frac{\zeta p}{R^2},
 \label{SZjunction}
\end{align}
and
\begin{equation}
\sin^2\theta_+=\frac{2\zeta^2M_+}{R^3}.
\label{SZjunction2}
\end{equation}
Their equation of motion shows that the shell is at rest with respect to the exterior Painlev\'e-Gullstrand time when
\begin{equation}
 R^2\sin2\Theta=2\zeta p\left(1+\frac{R}{\omega}\right),
 \label{SZrest}
\end{equation}
which is the condition $\partial M_+/\partial p\,|_R=0$.  At an outer-horizon endpoint, Eq. \eqref{metric} together with Eqs. \eqref{SZjunction} and  \eqref{SZjunction2} gives $\sin^2 2\theta_+=4\zeta^2/R^2$. The branch of Eq. \eqref{finalmass} selects $\theta_+=\tfrac12\arcsin(2\zeta/R)<\pi/4$, since $R\ge r_e=4\zeta/\sqrt{3}>2\zeta$. We use the principal inverse-sine branch $0\leq\Theta\leq\pi/2$ and $0\leq\theta_+<\pi/4$. For each $R>r_e$ at the outer horizon, we define $u=\theta_++\zeta p/R^2$. The junction condition can be inverted to give
\begin{align}
 W(p;R)&=\sqrt{R^2-2M_eR+\frac{R^4}{\zeta^2}\sin^2u}-R,
\end{align}
and 
\begin{align}
 m^2(p;R)&=W^2-p^2.
\end{align}
Only real solutions with $W\geq |p|$ are retained. The smallest admissible radius can be determined by
maximizing $H=W^2-p^2$ with respect to $p$ at fixed $R$.
Since the inverse sine in the junction condition is
defined on its principal branch, we have
$0\leq u\leq\pi/2$. Recalling that
$u=\theta_++\zeta p/R^2$, the admissible momentum
interval is therefore
\begin{equation}
 -\frac{\theta_+R^2}{\zeta}
 \leq p\leq
 \frac{(\pi/2-\theta_+)R^2}{\zeta}.
\end{equation}
 For an admissible negative momentum, $a=\zeta|p|/R^2$ satisfies $0<a\leq\theta_+$. Since $0<\theta_+<\pi/4$, we have $0\leq\theta_+-a$ and $\theta_++a\leq2\theta_+<\pi/2$. Thus its positive counterpart belongs to the same inverse-sine branch. Using the identity
\begin{equation}
 \sin^2(\theta_++a)-\sin^2(\theta_+-a)
 =\sin(2\theta_+)\sin(2a),
\end{equation}
one finds
$W(|p|;R)>W(-|p|;R)$ for $|p|>0$.
Consequently, on the physical branch $W\geq0$,
we have $H(|p|;R)>H(-|p|;R)$, and the maximum
of $H$ can only occur in the interval
\begin{equation}
 0\leq p\leq
 \frac{(\pi/2-\theta_+)R^2}{\zeta}.
\end{equation}

To establish the uniqueness of the maximum, we examine
the concavity of $H$ with respect to $p$ at fixed $R$.
Differentiating $W$ with respect to $p$ yields
\begin{equation}
 W_p=\frac{R^2\sin 2u}{2\zeta(W+R)},
\end{equation}
and
\begin{equation}
W_{pp}=\frac{\cos 2u-W_p^2}{W+R}.
\end{equation}
To bound $W_p^2$, we note that $p\geq0$ implies $\theta_+\leq u\leq\pi/2$, so $\sin^4u\geq\sin^4\theta_+$, and at the horizon, $R^4\sin^4\theta_+/\zeta^2=\alpha M_f^2/R^2=2M_fR-R^2$. Hence we write
\begin{equation}
 1-W_p^2=\frac{R^2-2M_eR+R^4\sin^4u/\zeta^2}{(W+R)^2}
 \geq\frac{2RE}{(W+R)^2}>0.
\end{equation}
Finally, since $W>0$ for $p\geq0$ and $R>r_e$, it follows that
\begin{equation}
 H_{pp}=2\frac{R(W_p^2-1)+W(\cos 2u-1)}{W+R}<0.
\end{equation}
Accordingly, $H$ is strictly concave on the full nonnegative principal-branch interval, not merely on its physical subset. Next, let $p_b=(\pi/2-\theta_+)R^2/\zeta$ denote its upper endpoint. At $p=0$, $W_0=\sqrt{R^2+2RE}-R>0$ and $W_p(0)=R/(W_0+R)$, whereas at $p_b$, $u=\pi/2$ and $W_p(p_b)=0$. Therefore, we get
\begin{equation}
 H_p(0)=\frac{2RW_0}{W_0+R}>0,
\end{equation}
and
\begin{equation}
 H_p(p_b)=-2p_b<0.
\end{equation}
Continuity and strict concavity imply a unique interior maximum. Since $H(0)=W_0^2>0$, this maximum satisfies $W>|p|$ and therefore is physical. Finally, its stationarity condition $H_p=0$ recovers Eq. \eqref{SZrest} with $\omega=W$.

For completeness, its dependence on the radius can be established without a numerical assumption. With $y=\zeta p/R^2$, $s=\sin(2y)/(2y)$, $t=(\sin y/y)^2$ (both defined by continuity at $y=0$) and $\chi=\cos 2\theta_+$, the same horizon relation reads
\begin{equation}
 W+\frac{W^2}{2R}=E+ps+\frac{p^2\chi t}{2R}.
 \label{SZbalance}
\end{equation}
At fixed $p\geq0$, the energy $E(R)=M_f(R)-M_e$
is strictly increasing, as established above.
Moreover, since $y=\zeta p/R^2$ decreases with
increasing $R$ for $p>0$, and both $\sin(2y)/(2y)$
and $(\sin y/y)^2$ are decreasing functions of $y$
on the admissible interval $0<y<\pi/2$, we have
$s_R,t_R>0$. For $p=0$, both functions are constant,
$s=t=1$. Finally, the outer-horizon condition gives
\begin{equation}
 \chi=\sqrt{1-\frac{4\zeta^2}{R^2}},
\end{equation}
and
\begin{equation}
 \chi_R=\frac{4\zeta^2}{R^3\chi}>0.
\end{equation}
Therefore, $E'>0$, $s_R,t_R\geq0$, and $\chi_R>0$.
Differentiating Eq. \eqref{SZbalance} with respect
to $R$ at fixed $p$ gives
\begin{align}
 (1+W/R)W_R={}&E'+ps_R+\frac{p^2}{2R}(\chi t)_R\nonumber\\
 &+\frac{W^2-p^2\chi t}{2R^2}>0
\end{align}
on the admissible branch, where $W^2\geq p^2$ and $\chi t\leq1$.  The positive momentum interval also expands as $R$ increases, because $\theta_+=\tfrac12\arcsin(2\zeta/R)$ decreases while $R^2$ increases. Since $W_R>0$ whenever $W\geq p$, a previously admissible momentum remains admissible at larger radii. Hence $m_{\max}(R)=\sqrt{\max_p H(p;R)}$ increases strictly. At $R=r_e$, $W(0)=0$ and $W_p<1$ for $p>0$, so $m_{\max}$ tends to zero. At large $R$, already $W(0)$ grows without bound. The first admissible radius is therefore the unique solution of $R_*m_{\max}(R_*)=\hbar/2$, and the minimum energy on this branch is $E_*=M_f(R_*)-M_e$. This proves the minimum among outer-horizon endpoints on the specified canonical branch. It does not prove that the endpoint is dynamically attainable by a physical lowering apparatus. In the classical limit $\zeta\to0$, the equations recover the Israel condition for a static shell, i.e., $M_+-M_-=m\sqrt{f_+}+m^2/(2R)$.

 For $\alpha\gg\hbar$, the dimensionless small parameter is $m/r_e\sim\hbar/(2r_e^2)$. At the minimizing horizon endpoint we use $p/r_e=O((m/r_e)^{2/3})$ and $(R-r_e)/r_e=O(p/r_e)$, a balance verified by the stationarity condition below. Expanding Eq. \eqref{SZbalance}, with $W=p+m^2/(2p)+\cdots$, $s=1+O((p/r_e)^2)$, $t=1+O((p/r_e)^2)$ and $\chi=1/2+O(p/r_e)$, gives
\begin{equation}
 E\simeq\frac{m^2}{2p}+\frac{p^2}{4r_e}.
\end{equation}
Also, stationarity implies $p^3\simeq m^2r_e$, with $\partial_p^2 E\simeq3/(2r_e)>0$. The horizon relation then gives $R_*-r_e\simeq\sqrt{3/8}\,p$. Finally, using $m\simeq\hbar/(2r_e)$, we obtain the leading-order
expression
\begin{equation}
 E_*\simeq\frac{3}{4}\frac{p^2}{r_e}
 \simeq\frac{3}{4\cdot2^{4/3}}\,
 \frac{\hbar^{4/3}}{r_e^{5/3}},
 \label{approxIII}
\end{equation}
which agrees asymptotically with the numerical result
in the limit $\hbar/\alpha\to0$.

\subsection{Comparison}
 The results are collected in Table \ref{tab:rules} and Fig. \ref{fig:gap}. The numerical entries are obtained from the full nonlinear equations at $\alpha/\hbar\simeq1.17$ and are outside the asymptotic regime. However, the last column instead applies in the formal limit $\hbar/\alpha\to0$. All three prescriptions recover the classical Israel shell relations in their classical limits, and Eqs. \eqref{junction} and \eqref{ham} coincide identically for RN at fixed charge, where the jumps of the Misner-Sharp and ADM masses are equal. On the contrary, for the qOS black hole, they differ.  The extremal horizon exists only because the quantum correction is of order unity there: $\alpha M_e^2/r_e^4=1/3$. Its existence is therefore a prediction of the adopted effective geometry, not an established result of the full quantum theory. We recall that for every $\alpha$ one has $\alpha M_e/r_e^3=1/2$ and, in the variables of Eq. \eqref{SZjunction}, $\theta_+=\pi/6$. The differences between the rules consequently do not disappear for $\alpha\gg\hbar$. In (III) the self-gravity of the shell depends on $p$, which for a shell at rest near the horizon in these slices is much larger than $m$, and this changes the power in Eq. \eqref{approxIII}.
\begin{table}[t]
 \centering
 
 \footnotesize
 \setlength{\tabcolsep}{3.5pt}
 \caption{Prescriptions compared at $\gamma=0.2375$, with $mR\ge\hbar/2$, $R_*$, $m_*$ and $E_*$ in units of $\sqrt{\hbar}$. The last column is the leading behaviour for $\alpha\gg\hbar$. (I) Israel, (II) Hamiltonian, and (III) continuous triads. Hod's RN result is $\hbar^2/(8M^3)$.}
 \label{tab:rules}
 \vspace{3pt}
 \begin{tabular}{lccccc}
 \hline
 Rule &  $R_*/\sqrt{\hbar}$ &  $m_*/\sqrt{\hbar}$ &  $E_*/\sqrt{\hbar}$ & $E_*/M_e$ & $\alpha\gg\hbar$\\
 \hline
 (I) & 1.50 & 0.33 & 0.05311 & 0.064 & $\hbar^2/(4r_e^3)$ \\
 (II) & 1.42 & 0.35 & 0.02871 & 0.035 & $\hbar^2/(16r_e^3)$ \\
 (III) & 1.69 & 0.30 & 0.1246 & 0.150 & $\frac{3\hbar^{4/3}}{4\cdot2^{4/3}r_e^{5/3}}$ \\
 \hline
 \end{tabular}
\end{table}

We should add that none of the three is derived from the full quantum theory. The effective model underlying (II) has a deformed covariance, so that the use of the shell proper time still requires checking \cite{FazziniShell}. The authors of \cite{Sahlmann} for the model (III) point to a lack of full covariance and show that their reduced shell action is not the integral of the metric proper time. Moreover, they find that a shell which bounces inside the trapped region has a spacelike segment there, and our endpoint, a shell at rest on the new horizon, lies on the boundary of that region. We do not say that any of the three prescriptions is the correct one.  In (III), $m$ is the dust rest-mass parameter in $\omega^2=m^2+p^2$, not a momentum-dependent rest mass. We impose the same localization bound on this parameter in all three models, without assuming that their operational notions of proper time or localization coincide. In particular, a stationary shell at the horizon is a formal limiting configuration, not a timelike static worldline on the horizon.  Maintaining a static shell arbitrarily close to the new nonextremal horizon would require unbounded proper acceleration, whereas the supporting apparatus is not included in our model.

\section{Summary and discussion}\subsection{Localization and range of validity}
Without a quantum localization bound, the assimilation
energy can be made arbitrarily small by reducing the
proper mass of the shell. Furthermore, the argument
does not uniquely determine the numerical coefficient
$\kappa$ in the localization condition
$mR\geq\kappa\hbar$. We have followed Refs. \cite{Hod,Garay} in taking $\kappa=1/2$. Hence, requiring, for instance, $R\ge2\pi\hbar/m$ would give $\kappa=2\pi$. Table \ref{tab:sens} shows that $E_*$ depends strongly on this choice.  The light-blue band in Fig. \ref{fig:gap} illustrates the sensitivity of prescription (I) over $1/4\leq\kappa\leq1$. For the larger value $\kappa=2\pi$, solving $R_*^4-2M_eR_*^3+\alpha M_e^2=\kappa^2\hbar^2$ gives $R_*/\sqrt{\hbar}\simeq3.04$ and $m_*/M_e\simeq2.49$ in (I). This is a sensitivity test of the nonlinear model, not a controlled physical prediction. This localization prescription is not fully consistent with the thin-shell idealization. When it is saturated with $\kappa=1/2$, the length $\hbar/(2m)$ equals the shell radius, so that the shell is not localized on a scale small compared with $R$. A localized wave packet also has a radial momentum dispersion even when its mean radial velocity vanishes. A controlled calculation of its energy would require a quantum shell state and an appropriate curved-spacetime localization prescription, as substituting a classical velocity for a quantum dispersion is not sufficient.
\begin{table}[t]
 \centering
 
 \footnotesize
 \caption{Sensitivity of $E_*/\sqrt{\hbar}$. Localization coefficient $\kappa$ at $\gamma=0.2375$. The last column gives the shell mass in prescription (I).}
 \label{tab:sens}
 \vspace{3pt}
 \begin{tabular}{lcccc}
 \hline
  & (I) & (II) & (III) & $m_*/M_e$ (I)\\
 \hline
 $\kappa=1/4$ & 0.019 & 0.008 & 0.059 & 0.22 \\
 $\kappa=1/2$ & 0.053 & 0.029 & 0.125 & 0.40 \\
 $\kappa=1$ & 0.129 & 0.091 & 0.242 & 0.71 \\
 $\kappa=2\pi$ & 0.740 & 0.709 & 0.996 & 2.49 \\

 \hline
 \end{tabular}
\end{table}

The shell is also not a small perturbation. In prescription (I), $m_*/M_e\simeq0.40$ at $\gamma=0.2375$, and for the earlier state-counting value $\gamma=\ln2/(\pi\sqrt3)$ \cite{Ashtekar} the shell is heavier than the black hole. For $\gamma=0.274$ \cite{Ghosh,Engle}, the three thresholds are approximately $0.0354$, $0.0161$ and $0.0985$ in Planck units.

It is instructive to compare with the scale at which the thermodynamic description fails.  Near extremality, writing $\delta r=r_+-r_e$, the horizon equation gives $M-M_e\simeq2\delta r^2/r_e$ and $f_r(r_+;M)\simeq4\delta r/r_e^2$. Consequently $T_H=\hbar f_r(r_+;M)/(4\pi)\simeq\hbar\sqrt{(M-M_e)/(2\pi^2r_e^3)}$, so the condition $M-M_e\simeq T_H$ gives
\begin{equation}
 \Delta M_{\rm br}\simeq\frac{\hbar^2}{2\pi^2r_e^3}.
 \label{breakdown}
\end{equation}
This is the same expression as for RN with $r_e$ replaced by $M$. The leading shell energy, in contrast, has coefficient $1/8$ for RN and $1/4$ or $1/16$ for qOS in (I) and (II), and a different power in (III).  Prescriptions (I) and (II) thus share the inverse-cubic scaling of the thermodynamic breakdown scale, with asymptotic ratios $\pi^2/2$ and $\pi^2/8$, respectively, while (III) does not share this power law. At $\gamma=0.2375$, Eq. \eqref{breakdown} gives $\Delta M_{\rm br}/\sqrt{\hbar}\simeq0.026$, whereas the positive solution of $\Delta M=T_H(M_e+\Delta M)$ using the unexpanded metric temperature gives approximately $0.016$. The latter yields $E_*/\Delta M_{\rm br}\simeq3.2$, $1.7$ and $7.6$ in (I), (II) and (III).

\subsection{Conclusions}

In this work, we have extended Hod's semiclassical thought
experiment to the extremal black hole of the original quantum
Oppenheimer-Snyder model. Unlike the Reissner-Nordstr\"om black
hole, the existence of an extremal configuration in this model
is a direct consequence of the quantum-gravitational correction
to the Schwarzschild geometry. To investigate the minimum
energy required to excite such a configuration, we considered
a neutral massive spherical shell surrounding the extremal
 black hole and examined the limiting configurations at which
a new outer horizon engulfs the shell in an idealized lowering
experiment.

We examined this process within three different shell
prescriptions: the ordinary Israel junction conditions and
two effective Hamiltonian formulations. In each case, we
determined the minimum admissible radius of the new horizon
subject to the quantum localization condition
$mR\geq\hbar/2$. Since the extremal mass is of the order of
the Planck mass for conventional values of the
Barbero-Immirzi parameter, we retained the full nonlinear
contribution of the shell rather than employing the
light-shell approximation.

Our analysis shows that the minimum assimilation energy
takes the general form
\begin{equation}
 E_*=\sqrt{\hbar}\,\mathcal{G}(\gamma),
\end{equation}
where the dimensionless function $\mathcal{G}(\gamma)$ depends
on the adopted shell prescription. For $\gamma=0.2375$,
we obtained $E_*/\sqrt{\hbar}\simeq 0.053$, $0.029$ and
$0.125$ for prescriptions (I), (II) and (III), respectively.
Furthermore, in the formal regime $\alpha\gg\hbar$, we
derived the leading-order expressions
\begin{equation}
 E_*\simeq
 \begin{cases}
  \displaystyle\frac{\hbar^2}{4r_e^3},
  & \text{(I)},\\[3mm]
  \displaystyle\frac{\hbar^2}{16r_e^3},
  & \text{(II)},\\[3mm]
  \displaystyle\frac{3}{4\cdot2^{4/3}}
  \frac{\hbar^{4/3}}{r_e^{5/3}},
  & \text{(III)}.
 \end{cases}
\end{equation}
Interestingly, while the first two prescriptions recover
the inverse-cubic dependence on the extremal length scale
characteristic of Hod's result, the third exhibits a
different power law.

The quantum correction thus plays a dual role in the
assimilation process. On the one hand, it generates the
extremal configuration and fixes its characteristic mass
and length scales. On the other hand, its explicit dependence
on the mass parameter modifies the relationship between the
proper energy of the shell and the change in the ADM mass.
The differences between the three prescriptions demonstrate
that knowledge of the quantum-corrected geometry alone is
not sufficient to determine the minimum assimilation energy.
The effective gravitational dynamics governing the shell
is equally important.

Finally, we emphasize that the energies obtained in this
work characterize the limiting assimilation process within
the adopted effective shell prescriptions and quantum
localization condition.  Both regions are restricted to the original marginally bound qOS geometry, and the mathematical endpoint minima do not establish that a physical lowering apparatus can approach them. They should not be interpreted as
universal lower bounds on the excitation energy of the
extremal black hole or as evidence for a discrete mass
spectrum.


\begin{thebibliography}{99}

\bibitem{Preskill} J. Preskill, P. Schwarz, A. Shapere, S. Trivedi, F. Wilczek, Limitations on the statistical description of black holes, \href{https://doi.org/10.1142/S0217732391002773}{Mod. Phys. Lett. A 6 (1991) 2353}.
\bibitem{Maldacena} J.M. Maldacena, L. Susskind, D-branes and fat black holes,  \href{https://doi.org/10.1016/0550-3213(96)00323-9}{Nucl. Phys. B 475 (1996) 679}.
\bibitem{MaldacenaStrominger} J. Maldacena, A. Strominger, Universal low-energy dynamics for rotating black holes, \href{https://doi.org/10.1103/PhysRevD.56.4975}{Phys. Rev. D 56 (1997) 4975}.
\bibitem{Heydeman} M. Heydeman, L.V. Iliesiu, G.J. Turiaci, W. Zhao, The statistical mechanics of near-BPS black holes, \href{https://doi.org/10.1088/1751-8121/ac3be9}{J. Phys. A 55 (2022) 014004}.
\bibitem{Iliesiu} L.V. Iliesiu, G.J. Turiaci, The statistical mechanics of near-extremal black holes, \href{https://doi.org/10.1007/JHEP05(2021)145}{J. High Energy Phys. 05 (2021) 145}.
\bibitem{Hod} S. Hod, The quantum mass gap of extremal black holes,  \href{https://doi.org/10.1016/j.physletb.2021.136425}{Phys. Lett. B 819 (2021) 136425}.
\bibitem{qOS} J. Lewandowski, Y. Ma, J. Yang, C. Zhang, Quantum Oppenheimer-Snyder and Swiss Cheese Models, \href{https://doi.org/10.1103/PhysRevLett.130.101501}{Phys. Rev. Lett. 130 (2023) 101501}.

\bibitem{FazziniShock} F. Fazzini, Non-uniqueness of shockwave evolution in a loop quantum gravity inspired model, \href{https://doi.org/10.1088/1402-4896/ae1be4}{Phys. Scr. 100 (2025) 115220}.
\bibitem{Giesel} K. Giesel, H. Liu, P. Singh, S.A. Weigl, Generalized analysis of a dust collapse in effective loop quantum gravity: Fate of shocks and covariance,  \href{https://doi.org/10.1103/PhysRevD.110.104016}{Phys. Rev. D 110 (2024) 104016}.
\bibitem{FazziniShell} F. Fazzini, Effective LQG dynamics of a thin shell and the fate of a collapsing star, \href{https://doi.org/10.1103/hj85-317t}{Phys. Rev. D 113 (2026) 026020}.
\bibitem{Bobula} M. Bobula, F. Fazzini, Quantum gravitational stellar evolution beyond shell-crossing singularities, \href{https://doi.org/10.1103/165q-lwmd}{Phys. Rev. D 113 (2026) 106016}.
\bibitem{Sahlmann} H. Sahlmann, C. Zhang, Dust shell in effective loop quantum black hole model, \href{https://doi.org/10.1103/r33z-17wy}{Phys. Rev. D 112 (2025) 084079}.
\bibitem{Israel} W. Israel, Singular hypersurfaces and thin shells in general relativity, \href{https://doi.org/10.1007/BF02710419}{Nuovo Cim. B 44 (1966) 1}.
\bibitem{Cafaro} L. Cafaro, J. Lewandowski, Status of Birkhoff's theorem in the polymerized semiclassical regime of loop quantum gravity,  \href{https://doi.org/10.1103/PhysRevD.110.024072}{Phys. Rev. D 110 (2024) 024072}.
\bibitem{Garay} L.J. Garay, Quantum gravity and minimum length,  \href{https://doi.org/10.1142/S0217751X95000085}{Int. J. Mod. Phys. A 10 (1995) 145}.
\bibitem{Domagala} M. Domagala, J. Lewandowski, Black-hole entropy from quantum geometry, \href{https://doi.org/10.1088/0264-9381/21/22/014}{Class. Quantum Grav. 21 (2004) 5233}.
\bibitem{Meissner} K.A. Meissner, Black-hole entropy in loop quantum gravity, \href{https://doi.org/10.1088/0264-9381/21/22/015}{Class. Quantum Grav. 21 (2004) 5245}.
\bibitem{Ashtekar} A. Ashtekar, J. Baez, A. Corichi, K. Krasnov, Quantum geometry and black hole entropy, \href{https://doi.org/10.1103/PhysRevLett.80.904}{Phys. Rev. Lett. 80 (1998) 904}.
\bibitem{Ghosh} A. Ghosh, P. Mitra, An improved estimate of black hole entropy in the quantum geometry approach, \href{https://doi.org/10.1016/j.physletb.2005.05.003}{Phys. Lett. B 616 (2005) 114}.
\bibitem{Engle} J. Engle, K. Noui, A. Perez, D. Pranzetti, Black hole entropy from the SU(2)-invariant formulation of type I isolated horizons,  \href{https://doi.org/10.1103/PhysRevD.82.044050}{Phys. Rev. D 82 (2010) 044050}.
\end{thebibliography}
\end{document}